\documentclass[pdflatex]{sn-jnl}

\usepackage[numbers,sort&compress,square]{natbib}   
\usepackage{graphicx}
\usepackage{amsmath,amssymb}
\usepackage{booktabs}
\usepackage{siunitx}
\usepackage{xurl}
\usepackage{lineno}
\makeatletter\def\fnum@figure{{\bfseries\figurename\space\thefigure.}}\def\fnum@table{{\bfseries\tablename\space\thetable.}}\makeatother   
\graphicspath{{figs/}}   
\renewcommand{\thetable}{\Roman{table}}   
\newcommand{\DW}{D/W}
\newcommand{\Tmax}{T_{\max}}
\newcommand{\etafl}{\eta_{\rm floor}}

\begin{document}

\title[Thermal--fluid modeling and defect criteria for porosity prediction in LPBF]{Thermal--fluid modeling and defect criteria for porosity prediction in laser powder bed fusion}

\author[1]{\fnm{Mehrdad} \sur{Zomorodiyan}}
\author*[1]{\fnm{Zhengtao} \sur{Gan}}\email{zhengtao.gan@asu.edu}
\affil[1]{\orgdiv{School of Manufacturing Systems and Networks}, \orgname{Arizona State University}, \orgaddress{\city{Mesa}, \state{AZ}, \postcode{85212}, \country{USA}}}

\abstract{The defect criteria that thermal--fluid simulations of laser powder bed fusion use to predict porosity are rarely tested against measurements. In this study, we proposed defect criteria derived from a multi-track, multi-layer thermal--fluid model to predict lack-of-fusion and keyhole porosity, and validated them against X-ray computed tomography (CT). The CT data cover Ti-6Al-4V cubes at 25 conditions of laser power, scan speed, hatch spacing and contour offset. Lack of fusion is flagged where the peak temperature stays below the solidus. Two keyhole criteria were tested. Superheat above boiling fails: both scan speeds reach similar peak temperatures, yet porosity differs tenfold. Slower scans give deeper, narrower pools, and porosity at both speeds follows one power law of the depth-to-width ratio. Matching the measured lack-of-fusion porosity requires a minimum powder absorptivity of about 0.5, twice the bare-plate value. With this absorptivity and the depth-to-width criterion, 12 of 17 power--velocity conditions fall within a factor of two of CT, and the contour-offset series, not used for calibration, is reproduced with its near-surface pores. Comparing with CT requires counting only remelted layers and detectable pores. With a constant fraction of about 5\% applied to the predicted unfused volume, the model matches the hatch-spacing series.}

\keywords{Laser powder bed fusion, Porosity prediction, Thermal--fluid modeling, Keyhole, Lack of fusion, X-ray computed tomography, Ti-6Al-4V}

\maketitle
\section{Introduction}
\label{sec:intro}

Porosity is a major process-induced defect in laser powder bed fusion (LPBF)~\cite{DebRoy2018}. Lack-of-fusion (LOF) pores form at low energy input, where neighboring tracks or successive layers fail to overlap~\cite{Tang2017}. Keyhole pores form at high energy input, when a deep vapor depression becomes unstable and collapses~\cite{Cunningham2019,Zhao2020}. For Ti-6Al-4V, X-ray computed tomography (CT) has been used to map how porosity varies with laser power, scan speed and hatch spacing~\cite{Cunningham2017,duPlessis2019,Gordon2020}.

Process models are used to choose process parameters and scan strategies in place of trial and error~\cite{Francois2017}, to judge the printability of new alloys~\cite{Mukherjee2016,Johnson2019} and to reduce defects and shorten part qualification~\cite{Mukherjee2019}. High-fidelity simulations that resolve the free surface and the vapor depression can predict pore formation directly, but their cost limits them to small domains: single tracks~\cite{Khairallah2016,Bayat2019} or a few tracks and layers~\cite{Bayat2019LOF}. Effective-medium thermal--fluid models with a volumetric heat source are cheap enough to simulate multi-track, multi-layer builds at many process conditions. Because they resolve neither the powder particles nor the vapor depression, pores do not form in them, and porosity has to be inferred from computed thermal descriptors and melt-pool dimensions~\cite{Tang2017,Johnson2019}.

Existing models infer porosity from different quantities. Geometric criteria compare the melt-pool depth and width with the layer thickness and hatch spacing to decide whether neighboring tracks and layers overlap~\cite{Tang2017,Mukherjee2016,Promoppatum2022}. Thermal models apply the same idea to a computed temperature field. One approach uses the peak temperature $\Tmax$ reached at each point: material that never reaches the solidus is counted as unfused powder~\cite{BrunaRosso2018,Ulke2026}, and material heated above the boiling point as prone to keyholing~\cite{Ulke2026}. Melt-pool dimensions are also used, for example in printability maps that flag keyholing when the melt pool is deep relative to its width (depth-to-width ratio above about 0.67)~\cite{Johnson2019}, or through a dimensionless keyhole number~\cite{Gan2021}. These criteria are mostly used to classify regions of the process window. The few studies that compared predicted with measured porosity did so within one regime or at a few conditions: lack-of-fusion porosity above about 1\% at a single power~\cite{Promoppatum2022} or at six conditions~\cite{Ulke2026}, or pores formed by entrapped powder~\cite{Wassermann2025}. To our knowledge, no mechanistic model has been compared with measured porosity across a whole process window, from lack of fusion to keyholing.

In this work we develop defect criteria for porosity on a multi-track, multi-layer thermal--fluid model (PHOENIX~\cite{PHOENIX}): a lack-of-fusion criterion based on the peak temperature, two keyhole criteria, one based on the superheat and one on the melt-pool aspect ratio, and a readout, a set of rules that takes from the simulation the porosity CT would measure: only in layers already remelted by later ones, and only in pores large enough to detect. We test them against the CT data of du Plessis~\cite{duPlessis2019}, using 25 of the 30 Ti-6Al-4V cubes built on one machine: a power--velocity ($P$--$v$) map from lack of fusion to keyholing, a hatch-spacing series and a contour-offset series (the other five cubes vary the stripe overlap or the layer thickness, or repeat the nominal process). Because lack-of-fusion and keyhole porosity dominate at opposite ends of the $P$--$v$ map, and the readout can be applied step by step, the errors from the absorbed energy, the keyhole criterion and the readout can be examined separately. The hatch and contour series, which were not used for calibration, then test the result. A reduced simulation domain makes the 25-condition campaign several times cheaper.

\section{Methods}
\label{sec:methods}

\subsection{Thermal--fluid model}
\label{sec:model}
\begin{figure}[t]
\centering
\includegraphics[width=\textwidth]{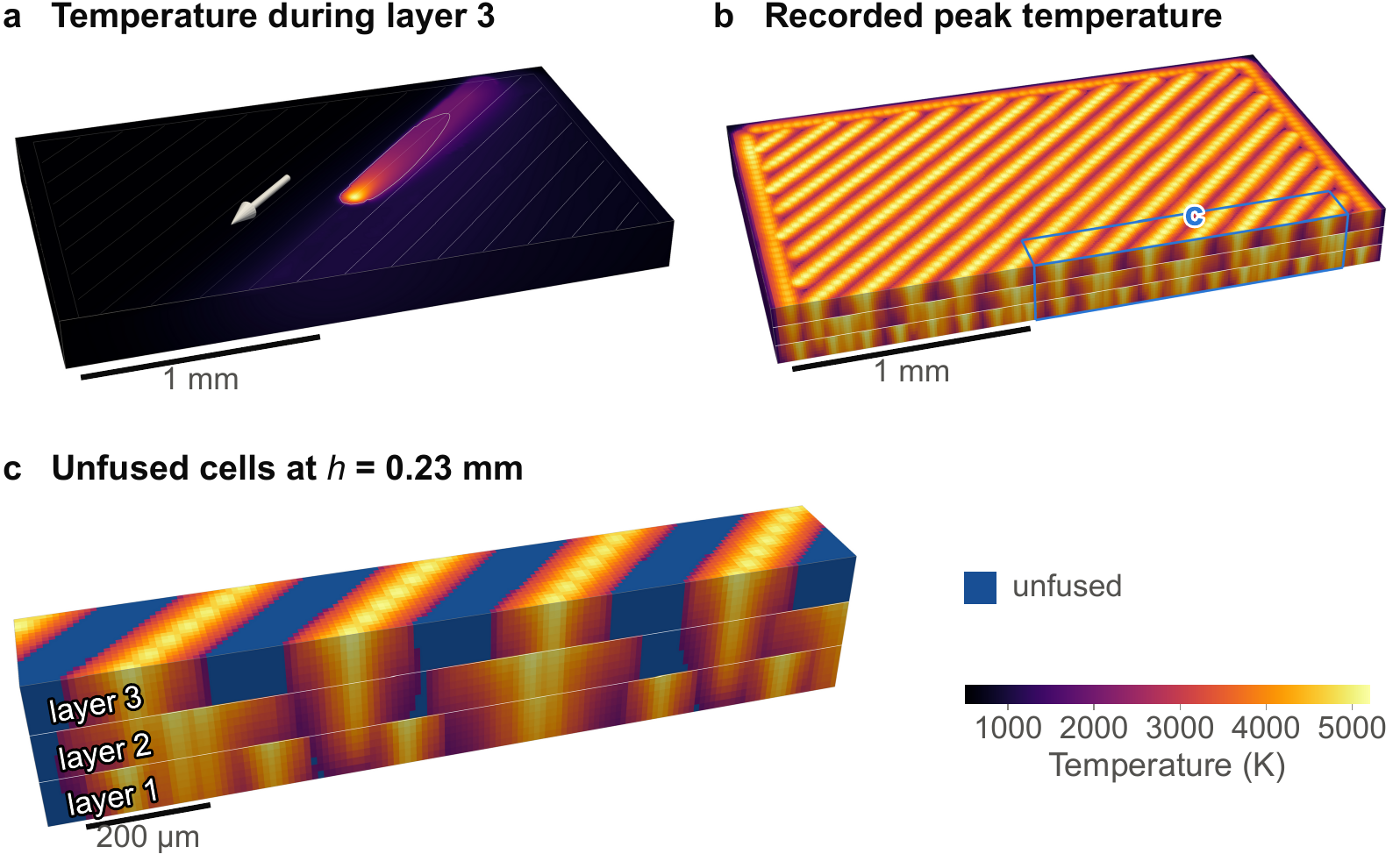}
\caption{Model output for the \SI{2.5}{mm} scan square at the nominal process (\SI{280}{W}, \SI{1200}{mm/s}, powder absorptivity), cut across the layer-1 tracks. (a) Temperature while a layer-3 hatch track is scanned; thin lines: scan path, bright where already scanned; white loop: liquidus. (b) Peak temperature recorded on the defect mesh after three layers. (c) The block outlined in (b), at a hatch spacing of \SI{0.23}{mm}; cells that never reached the solidus (blue) count as lack of fusion. Thickness exaggerated threefold in (b) and (c).}
\label{fig:model}
\end{figure}

Simulations use the PHOENIX thermal--fluid solver (Process-resolved Hybrid Omniphysics Engine for Nonlinear In-situ X-evolution)~\cite{PHOENIX}, written in Fortran and run on its graphics processing unit (GPU) build (OpenACC). The model couples heat transfer with Marangoni-driven melt flow, treats melting and solidification with the fixed-grid enthalpy method of Voller and Prakash~\cite{Voller1987}, and represents the laser as a volumetric Gaussian source. A uniform \SI{10}{\micro m} mesh in $x$--$y$ follows the beam inside an adaptive window, the powder layers are resolved with \SI{5}{\micro m} cells in $z$, and the time step is \SI{40}{\micro s}. Each case is a three-layer build with a bidirectional hatch, rotated by \ang{67} between layers, and one contour loop per layer. The substrate starts at a preheat of \SI{500}{K} and each powder layer is laid at \SI{293}{K}; a layer ends with a \SI{10}{ms} laser-off period, after which the substrate and the layers already built are reset to \SI{500}{K} before the next layer is laid. Figure~\ref{fig:model}a shows the temperature field of such a build while its third layer is scanned. The porosity is taken from the first layer after the second and third layers have remelted it (Section~\ref{sec:readoutmethod}), so three layers are enough. We checked this at the nominal process (\SI{280}{W}, \SI{1200}{mm/s}, hatch spacing \SI{0.14}{mm}; Section~\ref{sec:expref}), the setting that du Plessis used as the benchmark for this machine and the condition shared by all three CT series. With the bare-plate absorptivity, the LOF fraction of the first layer is 0.0637\% with three layers and 0.0643\% with five. The \SI{500}{K} preheat approximates the heat left by the previous layers, which a three-layer build cannot accumulate by itself. Table~\ref{tab:props} lists the material properties and model parameters.

\begin{table}[t]
\caption{Ti-6Al-4V properties and model parameters. $T$ in K.}
\label{tab:props}
\centering
\small
\begin{tabular}{llr}
\toprule
Quantity & Symbol & Value \\
\midrule
Density, solid / liquid / powder bed & $\rho$ & 4420 / 3920 / 2270 \si{kg\,m^{-3}} \\
Solidus / liquidus / boiling temperature & $T_s$ / $T_l$ / $T_b$ & 1878 / 1928 / 3315 K \\
Latent heat of fusion & $L_f$ & \SI{286}{kJ\,kg^{-1}} \\
Specific heat, solid & $c_{p,s}$ & $0.18\,T+492$ \si{J\,kg^{-1}K^{-1}} \\
Specific heat, liquid & $c_{p,l}$ & \SI{831}{J\,kg^{-1}K^{-1}} \\
Thermal conductivity, solid & $k_s$ & $0.0135\,T+2.65$ \si{W\,m^{-1}K^{-1}} \\
Thermal conductivity, liquid / powder bed & $k_l$ / $k_p$ & 30 / 0.2 \si{W\,m^{-1}K^{-1}} \\
Dynamic viscosity, liquid & $\mu$ & \SI{3.5e-3}{Pa\,s} \\
Surface-tension coefficient & $d\gamma/dT$ & \SI{-2.6e-4}{N\,m^{-1}K^{-1}} \\
Volumetric thermal expansion, liquid & $\beta$ & \SI{5e-5}{K^{-1}} \\
Emissivity & $\varepsilon$ & 0.35 \\
\midrule
Beam radius ($1/e^2$) & $a$ & \SI{50}{\micro m} \\
Layer thickness / preheat & -- & \SI{30}{\micro m} / \SI{500}{K} \\
Mesh, $x$--$y$ / $z$; time step & -- & 10 / \SI{5}{\micro m}; \SI{40}{\micro s} \\
\bottomrule
\end{tabular}
\footnotetext{Densities of the solid and liquid, transition temperatures, latent heat and the specific heat and conductivity of the solid and liquid follow Mills~\cite{Mills2002} and Boivineau et al.~\cite{Boivineau2006}. The powder-bed density corresponds to a packing fraction of 0.513. The viscosity and the surface-tension coefficient are close to the levitation measurements of Mohr et al.~\cite{Mohr2020} (about \SI{4}{mPa\,s} at the liquidus and \SI{-1.9e-4}{N\,m^{-1}K^{-1}}). The boiling temperature, the expansion coefficient, the emissivity and the powder-bed conductivity are assumed values typical of LPBF simulations; the powder-bed conductivity is about 3\% of the bulk solid value at room temperature.}
\end{table}

\paragraph{Laser coupling} The absorptivity $\eta$ and the source depth $d_{\rm src}$ are computed for each case from the enthalpy-based scaling laws that Ye et al.~\cite{Ye2019} obtained by calorimetry on Ti-6Al-4V ($H_m=\SI{5.233e9}{J\,m^{-3}}$, $A_m=0.26$):
\begin{equation}
\begin{gathered}
x=\frac{A_mP}{\pi H_m v a^2},\qquad A_e=0.70\left[1-e^{-0.66x}\right],\\
\eta=\max\left(\etafl,\;A_e\right),\qquad
d_{\rm src}=\max\!\left(d_{\min},\;0.60\,\frac{\eta P}{\pi H_m v a}\right).
\end{gathered}
\label{eq:coupling}
\end{equation}
Here $a$ is the $1/e^2$ beam radius and $d_{\min}=\SI{30}{\micro m}$. The fit of Ye et al.\ was obtained on a bare plate and gives $\eta=A_m=0.26$ at low power. A powder bed absorbs more, because light is reflected several times between the particles: at low power, powder layers absorb about twice as much as bare plates~\cite{Trapp2017}, and Ye et al.\ found the same trend for Ti-6Al-4V powder~\cite{Ye2019}. We therefore compare two values of the minimum absorptivity $\etafl$ in Eq.~\eqref{eq:coupling}: the minimum bare-plate absorptivity, $\etafl=A_m=0.26$, and a minimum powder absorptivity, $\etafl=0.50$, inferred from the CT data as described in Section~\ref{sec:protocol}. Raising the minimum to 0.50 changes $\eta$ only where the bare-plate law gives less than 0.50: below \SI{360}{W} at \SI{1200}{mm/s} and below \SI{240}{W} at \SI{800}{mm/s}. Contour segments use the same laws at $P_c=0.536P$, evaluated at the hatch speed $v$.

\paragraph{Governing equations} The melt is treated as an incompressible laminar fluid. Energy is solved in enthalpy form, with the sensible enthalpy $h=\int c_p\,dT$ and a liquid fraction $f_l$ that varies linearly between the solidus and the liquidus,
\begin{equation}
\rho\frac{\partial h}{\partial t}+\rho\,\mathbf{u}\cdot\nabla h=\nabla\cdot\left(\frac{k}{c_p}\nabla h\right)-\rho L_f\left[\frac{\partial f_l}{\partial t}+\nabla\cdot(\mathbf{u}f_l)\right]+S,
\label{eq:energy}
\end{equation}
where the laser source $S$ is a Gaussian of $1/e^2$ radius $a$ in the plane and uniform over the depth $d_{\rm src}$ below the surface, $S=2\eta P\exp(-2r^2/a^2)/(\pi a^2 d_{\rm src})$, with $\eta$ and $d_{\rm src}$ from Eq.~\eqref{eq:coupling}. Momentum carries a damping term of Carman--Kozeny type in the mushy zone and a Boussinesq buoyancy term,
\begin{equation}
\rho\left(\frac{\partial\mathbf{u}}{\partial t}+\mathbf{u}\cdot\nabla\mathbf{u}\right)=-\nabla p+\nabla\cdot\left[\mu\left(\nabla\mathbf{u}+\nabla\mathbf{u}^{\rm T}\right)\right]-\frac{180\,\mu}{d^2}\,\frac{(1-f_l)^2}{f_l^3+\delta}\,\mathbf{u}+\rho_s g\beta\,(T-T_s)\,\mathbf{e}_z,
\label{eq:momentum}
\end{equation}
with $\nabla\cdot\mathbf{u}=0$, $d=\SI{10}{\micro m}$, a length of the order of the dendrite arm spacing, $\delta=10^{-3}$ and $\rho_s$ the solid density. The simulations reported here used $f_l$ in place of $f_l^3$ in the denominator; at the nominal process this changes the steady pool depth and peak temperature by less than 0.05\%, the width by 0.4\% and the lack-of-fusion fraction not at all.
At the top surface the Marangoni stress $\mu\,\partial\mathbf{u}_t/\partial z=f_l\,(d\gamma/dT)\,\nabla_t T$ drives the flow, and heat is lost by radiation to the ambient at \SI{293}{K}. The bottom face is held at the preheat temperature, and the top and lateral faces lose heat by convection to the ambient with \SI{5}{W\,m^{-2}K^{-1}}. Powder is a continuum with the powder-bed density and conductivity of Table~\ref{tab:props} until it first reaches the solidus, after which it takes the liquid and solid properties; once a layer is finished, powder left unfused inside its scanned area is given solid properties, although it still counts as unfused in the defect criteria. Properties are temperature dependent and mixed by $f_l$ in the mushy zone. Evaporation and the vapor depression are not modeled; in columns whose surface temperature exceeds $T_b$, the velocity is set to zero before each momentum solve.

\paragraph{Numerical method} The equations are discretized by finite volumes on a staggered structured grid with the power-law convection--diffusion scheme and first-order implicit time stepping. Pressure and velocity are coupled by the SIMPLE algorithm (semi-implicit method for pressure-linked equations), the linear systems are solved by line-by-line tridiagonal-matrix (TDMA) sweeps with under-relaxation 0.7, and the momentum equations are solved only in a box around the melt pool. Each time step is iterated until the summed absolute residual of the energy equation, normalized by a fixed reference of \SI{300}{W}, falls below $5\times10^{-3}$ (at most 200 iterations). A refined window of \SI{10}{\micro m} cells brackets the pool; its position is checked every four steps and the mesh is rebuilt when the window has moved by a cell, with a volume-averaging remap of the fields, and outside the window the cells grow by at most a factor of 1.5 per cell to a uniform coarse size. The code is cited as its release PHOENIX-1.0~\cite{PHOENIX}; the simulations were run with an earlier version (see Data availability).

\subsection{Reduced-size domain}
\label{sec:reducedmethod}
All 25 conditions were simulated on a reduced domain, a \SI{2.5}{mm} scan square in a \SI{3.5}{mm} domain, instead of the \SI{5}{mm} cube. The size of the part affects the defect criteria mainly through the time before the beam returns to a neighboring track: shorter tracks shorten this time and leave the neighboring track hotter. We therefore lengthen the laser-off time before hatch track $i$ until every point sees the same return time as in the \SI{5}{mm} cube:
\begin{equation}
t_{{\rm gap},i}=t_{\rm turn}+\frac{\Delta L_{i-1}+\Delta L_i}{2v},\qquad \Delta L_i=L^{\rm ref}_i-L_i,
\label{eq:gap}
\end{equation}
where $L_i$ and $L^{\rm ref}_i$ are the lengths of track $i$ in the reduced and reference outlines. To check the reduction, five conditions of the $P$--$v$ map (150, 224, 280 and \SI{364}{W} at \SI{1200}{mm/s}, from lack of fusion through the porosity minimum and the nominal process to keyholing, and \SI{200}{W} at \SI{800}{mm/s}) were also simulated on the full-size domain, with the bare-plate absorptivity (Section~\ref{sec:cost}).

\subsection{Defect recording and criteria}
\label{sec:criteria}
The temperature and melt-pool history of each condition is recorded on a defect mesh, defect criteria convert this history into LOF and keyhole porosity, and a readout that follows the CT measurement (Section~\ref{sec:readoutmethod}) gives the value compared with experiment. Two keyhole criteria are compared, one based on the superheat above the boiling point and one on the melt-pool aspect ratio.

At every time step the temperature is interpolated onto a uniform $10\times10\times\SI{5}{\micro m}$ defect mesh that covers the domain, and the running maximum $\Tmax(\mathbf{x})$ is stored. Because the melt pool at the nominal process is about three layers deep, powder left unfused in layer $N$ can be melted by later layers. The recording window therefore spans the current layer and the three layers below it, and it is merged into a stack fixed in the laboratory frame at every layer change (Fig.~\ref{fig:model}b). The solver also returns, at every step, the pool depth $D$ and its width $W$ at the surface across the hatch direction of layer~1, both bounded by the solidus. Every column within $W/2$ of the beam center records, for each layer, the largest pool depth reached under it while the laser is on, $D_{\rm pass}$, and the pool width at that instant, $W_{\rm pass}$.

\paragraph{Lack-of-fusion criterion} A cell whose $\Tmax$ never reached $T_s$ is unfused powder and is counted in full as pore volume (Fig.~\ref{fig:model}c).

\paragraph{Keyhole criterion, superheat-based} The keyhole (KH) fraction is a function of the superheat above a threshold $T^\ast$, $v_{\rm KH}=k\langle\max(0,(\Tmax-T^\ast)/T^\ast)^n\rangle$, averaged over the cells of the readout volume. We scanned $T^\ast\in[3315,5000]$~K and $n\in\{1,\dots,12\}$, refitted $k$ for each pair to the ten keyhole-side points of the $P$--$v$ map (the conditions above the porosity minimum of each speed; Section~\ref{sec:expref}), and use the best-fitting pair.

\paragraph{Keyhole criterion, aspect-ratio-based} The keyhole fraction is a power of the pass aspect ratio recorded in each column, averaged over the readout volume,
\begin{equation}
v_{\rm KH}=a\left\langle\left(\frac{D_{\rm pass}}{W_{\rm pass}}\right)^{m}\right\rangle_{\text{buried layer}},\qquad m=8,\quad a=0.477\%,
\label{eq:kh}
\end{equation}
with $a$ and $m$ fitted in log space to the same ten keyhole-side points (Section~\ref{sec:protocol}). This criterion is mechanistic in that it takes the melt-pool aspect ratio as input, the quantity that governs the stability of the vapor depression; its coefficients apply to the printing material and machine used here.

\subsection{Readout comparable to CT}
\label{sec:readoutmethod}
The CT values describe the interior of finished cubes. We therefore read the model porosity in the first layer after two remelts (buried layer~1 of the three-layer build), inside the scan area except a strip \SI{30}{\micro m} wide along its edge, as in the CT analysis, which removed the outer three voxels of each cube before counting pores~\cite{duPlessis2019}. LOF cells are grouped into 26-connected pores, and only pores extending at least \SI{20}{\micro m} in every direction, the CT detection limit, are counted. This rule is stricter than that of the CT analysis, which counts every pore of at least 8 voxels whatever its shape. Applied to the simulated 3-D fields, the rule of the CT analysis gives 1.35 times more LOF at \SI{150}{W} and 1.5 times more at \SI{224}{W}, both at \SI{1200}{mm/s}, where many pores are thinner than \SI{20}{\micro m}, and changes the totals of the hatch and contour cases by less than 10\%. LOF at the hatch--contour gap forms a band along the perimeter, so its volume fraction scales with perimeter/area, which is twice as large in the reduced domain as in the \SI{5}{mm} cube. When the LOF of buried layer~1 is below 0.2\%, most of it lies in this band, so the whole LOF value is halved. The total is $v_{\rm tot}=v_{\rm LOF}^{\geq\SI{20}{\micro m}}+v_{\rm KH}$. The keyhole part of the hatch and contour cases is evaluated for each case: 0.027--0.034\% in the hatch series, whose narrower pools have a larger depth-to-width ratio (Section~\ref{sec:heldout}), and 0.013--0.017\% in the contour series, against 0.013\% at the nominal process.

\subsection{Calibration and error measures}
\label{sec:protocol}
Two quantities were inferred from the CT data, both from the $P$--$v$ map only. The first is the minimum powder absorptivity. The runs with bare-plate absorptivity at each speed give the LOF fraction as a function of the absorbed power. For each LOF-side point (Section~\ref{sec:expref}) we read from this curve, interpolating in log space, the absorbed power $Q_{\rm eq}$ that gives the CT porosity; $\eta_{\rm eff}=Q_{\rm eq}/P$ is the absorptivity implied by CT, and $\etafl$ is set to 0.50, the rounded mean of these values. The second is the pair $(a,m)$ of the aspect-ratio-based criterion, Eq.~\eqref{eq:kh}, fitted in log space to the ten keyhole-side points. The hatch-spacing and contour-offset series were not used and serve as held-out tests. No parameter was adjusted for individual cases. In the Results, the two combinations compared are called the bare-plate absorptivity / superheat model (minimum bare-plate absorptivity with the superheat-based criterion) and the powder absorptivity / aspect ratio model (minimum powder absorptivity with the aspect-ratio-based criterion). The two models are read in the same way except for the detection limit: the bare-plate absorptivity / superheat model counts every unfused cell of buried layer~1 as pore, as earlier thermal models do~\cite{BrunaRosso2018,Ulke2026}, whereas the powder absorptivity / aspect ratio model counts only pores at least \SI{20}{\micro m} across (Section~\ref{sec:readoutmethod}). We report the ratio of model to CT porosity, the number of conditions within a factor of 2, and a typical error factor $10^{\rm rms}$, where rms is the root-mean-square of $\log_{10}(\text{model}/\text{CT})$.

\paragraph{Use of AI tools} An artificial-intelligence (AI) assistant (Claude, Anthropic) was used to help edit the text, check references against publisher records and script figures. The authors reviewed all content and take full responsibility for it.

\subsection{Experimental reference}
\label{sec:expref}
The reference builds~\cite{duPlessis2019} are \SI{5}{mm} Ti-6Al-4V cubes made on an EOS M290 with \SI{30}{\micro m} layers, a \ang{67} rotation between layers and one \SI{5}{mm} wide scan stripe per layer. Each layer is outlined by two contour tracks at a power of $0.536P$, where $P$ is the hatch power; in the power sweeps the contour power was scaled with the hatch power at the ratio of the nominal process, \SI{150}{W} to \SI{280}{W} (Table S1 of Ref.~\cite{duPlessis2019}). The contour speed is not reported, and we use \SI{1200}{mm/s} for the contour in all runs, including the \SI{800}{mm/s} sweep. Porosity was measured by CT at a \SI{10}{\micro m} voxel size, and only pores of at least 8 voxels ($2\times2\times2$) were counted, so the smallest detected pore is about \SI{20}{\micro m} across. We use three sweeps. The $P$--$v$ map covers $P=100$--\SI{364}{W} at \SI{1200}{mm/s} and 90--\SI{360}{W} at \SI{800}{mm/s}, with hatch spacing $h=\SI{0.14}{mm}$ (17 points). The hatch series covers $h=0.14$--\SI{0.23}{mm} at \SI{280}{W} (4 points). The contour-offset series widens the gap between the outermost hatch track and the contour outline from 0.015 to \SI{0.15}{mm} at \SI{280}{W} (6 points), so that the hatch and the contour overlap less and less. The three sweeps share the nominal process, \SI{280}{W} and \SI{1200}{mm/s} with $h=\SI{0.14}{mm}$ and a \SI{150}{W} contour at a \SI{0.015}{mm} offset, so they contain 25 distinct conditions. The CT porosity at the nominal process is 0.011--0.013\%.

The CT data give one porosity value per cube and do not identify the pore type. We call the conditions at powers below the porosity minimum of each sweep LOF-side points and those above it keyhole-side points, after the lack-of-fusion and keyhole regimes named by du Plessis~\cite{duPlessis2019}; the two minima, \SI{224}{W} at \SI{1200}{mm/s} and \SI{160}{W} at \SI{800}{mm/s}, belong to neither side. These labels follow from a rule rather than from observed pore shapes and serve only to select the points from which the absorptivity is inferred and to which the keyhole criterion is fitted (Section~\ref{sec:protocol}).

\section{Results}
\label{sec:results}

\subsection{Calibrated power--velocity map}
\label{sec:calmap}
The two models differ in readout only by the detection limit (Section~\ref{sec:protocol}); Section~\ref{sec:readout} shows how much each step of the readout changes the porosity.

\begin{figure}[t]
\centering
\includegraphics[width=\textwidth]{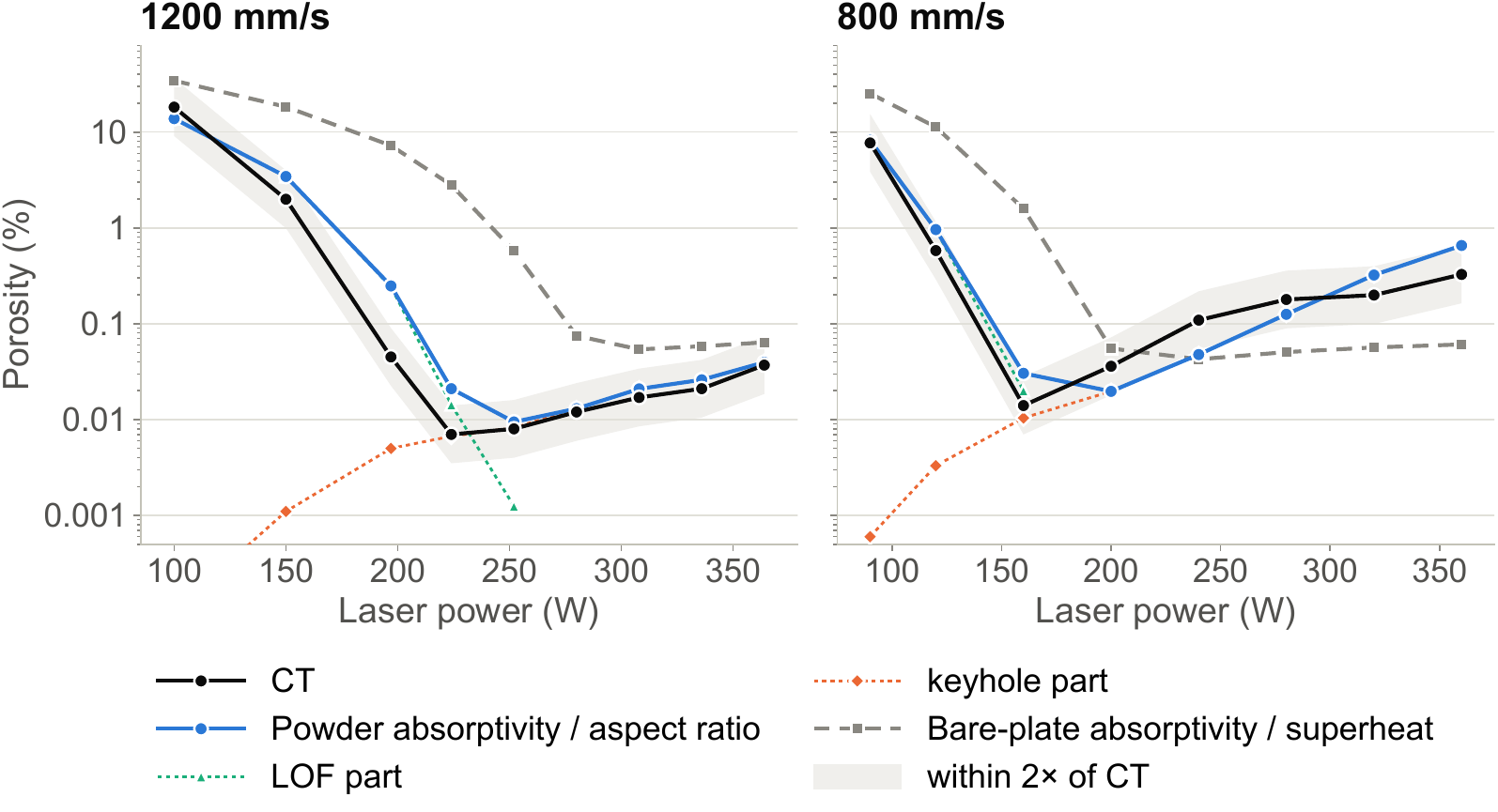}
\caption{Porosity across the power--velocity map at $h=\SI{0.14}{mm}$: CT~\cite{duPlessis2019} and the two models. Bare-plate absorptivity / superheat: minimum bare-plate absorptivity with the superheat-based keyhole criterion. Powder absorptivity / aspect ratio: minimum powder absorptivity $\etafl=0.50$ with the aspect-ratio-based criterion of Eq.~\eqref{eq:kh}, shown with its CT-visible LOF part and its keyhole part.}
\label{fig:pv}
\end{figure}

\paragraph{Bare-plate absorptivity / superheat model} The porosity predicted by the bare-plate absorptivity / superheat model differs from CT by up to a factor of 400, and only 3 of the 17 points are within a factor of 2 (Fig.~\ref{fig:pv}, gray). Over all 25 conditions, 4 are within a factor of 2 and the typical error factor is 16. Applying the detection limit lowers the largest deviation to a factor of about 190, but still only 3 of the 17 points are within a factor of 2.

On the LOF side, the predicted LOF boundary, the power below which lack-of-fusion porosity rises, lies 30--50~W too high at both speeds. At \SI{224}{W} and \SI{1200}{mm/s}, where the CT porosity is already at its minimum (0.007\%), the model still leaves 2.5\% of the layer interior unfused between tracks. These cells never melt, so any LOF criterion would count them as unfused, and the position of the boundary is therefore set by the absorbed energy rather than by the form of the criterion. On the keyhole side, no $(T^\ast,n)$ pair of the superheat-based criterion fits the data. Evaluated with the powder absorptivity, as in Table~\ref{tab:fits}, the best pair has a typical error factor of 3.3, and all pairs over-predict the \SI{1200}{mm/s} points by up to a factor of 5 and under-predict the \SI{800}{mm/s} points by up to a factor of 5.7. Without evaporation the peak temperature recorded in buried layer~1 reaches 4400--5400~K, and 49--92\% of the cells of buried layer~1 exceed the boiling point at every condition from the porosity minimum upward, including the nominal process, where CT gives 0.012\%.

\begin{figure}[t]
\centering
\includegraphics[width=0.70\textwidth]{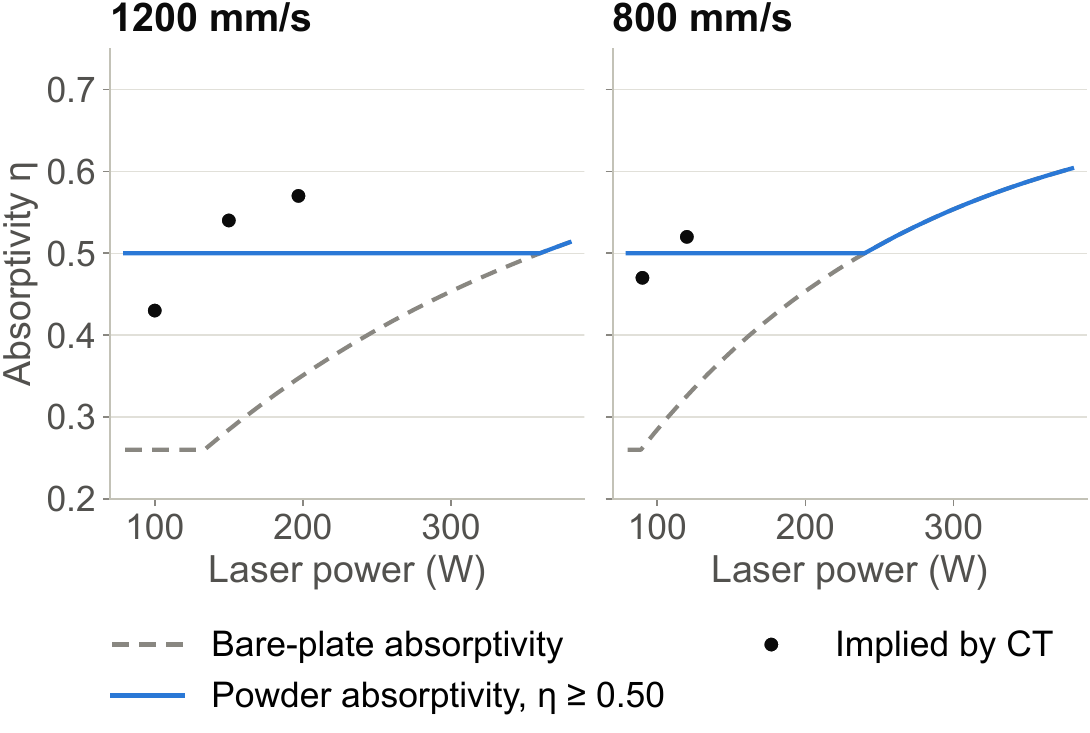}
\caption{Absorptivity versus laser power at the two scan speeds: bare-plate law of Ye et al.~\cite{Ye2019}, the same law with the minimum powder absorptivity $\etafl=0.50$, and values implied by the CT porosity at the LOF-side points.}
\label{fig:eta}
\end{figure}

\paragraph{Minimum powder absorptivity} The inversion of Section~\ref{sec:protocol} gives $\eta_{\rm eff}=0.43$--0.57 at the five LOF-side points of both speeds (Fig.~\ref{fig:eta}), and we use $\etafl=0.50$. With this value, the predicted LOF boundary agrees with the measured one at both speeds (Fig.~\ref{fig:pv}, green). At the lowest powers the LOF consists of continuous channels between tracks, 117--\SI{151}{\micro m} in equivalent diameter, which are large enough for CT to resolve; the model matches these points with model-to-CT ratios of 0.76--1.7. The CT slice at \SI{100}{W} shows unmelted particles inside such voids~\cite{duPlessis2019}, so CT may count only part of each channel as pore, whereas the model counts all of it; the consequence for the inferred absorptivity is given in Section~\ref{sec:discussion}.

\begin{figure}[t]
\centering
\includegraphics[width=\textwidth]{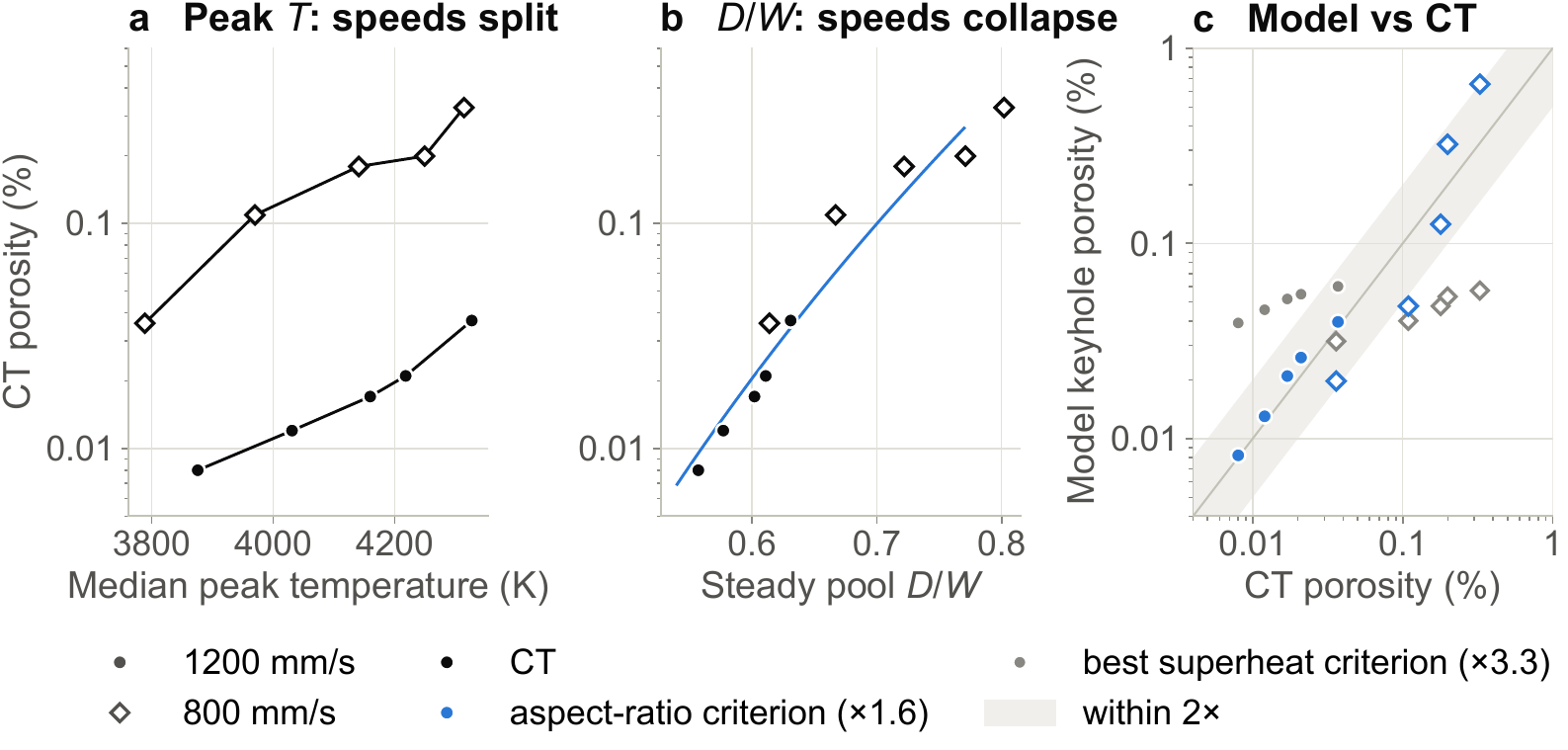}
\caption{Keyhole side of the power--velocity map (ten conditions). (a) CT porosity versus median peak temperature. (b) CT porosity versus steady layer-1 melt-pool depth/width ratio (tracks 9--18), with a power-law fit. (c) Model keyhole porosity versus CT for the best superheat-based criterion and the aspect-ratio-based criterion of Eq.~\eqref{eq:kh}, with their typical error factors.}
\label{fig:kh}
\end{figure}

\paragraph{Aspect-ratio-based criterion} The superheat-based criteria fail because $\Tmax$ is set locally under the beam and depends little on scan speed. On the keyhole side, the median $\Tmax$ covers nearly the same range at both speeds, 3790--4330~K, yet at similar peak temperatures the CT porosity is about ten times higher at \SI{800}{mm/s} (Fig.~\ref{fig:kh}a). The melt-pool shape, by contrast, changes with speed: slower scans give deeper and relatively narrower pools, and the steady pool aspect ratio $\DW$ of layer~1 is 0.56--0.63 at \SI{1200}{mm/s} and 0.61--0.80 at \SI{800}{mm/s}. Plotted against the steady pool $\DW$, the ten keyhole-side CT points of both speeds fall on one power law, $v=3.88(\DW)^{10.3}$, with a typical error factor of 1.3 (Fig.~\ref{fig:kh}b). Table~\ref{tab:fits} compares this with other indicators fitted to the same ten points. The $\Tmax$-based indicators have typical error factors of 2.5--3.3, the pool depth alone 1.6 and the aspect ratio 1.3, which implies that the melt-pool aspect ratio is a better descriptor of keyhole porosity than the peak temperature or the superheat. The criterion we use, Eq.~\eqref{eq:kh}, fits slightly less well than the steady-pool fit, with a typical error factor of 1.6 (Fig.~\ref{fig:kh}c), but it does not need a steady melt pool. It uses the depth-to-width ratio recorded at each point of the layer, so it also counts the relatively deeper pools at track ends and can be applied to any scan path, whereas the steady-pool fit gives a single value per condition.

\begin{table}[t]
\caption{Keyhole porosity indicators fitted to the ten keyhole-side CT points as $v=aX^m$ (per case) or $v=a\langle q^m\rangle$ (per cell, with $q$ the superheat of Section~\ref{sec:criteria} or $D_{\rm pass}/W_{\rm pass}$). A negative $m$ means that the porosity falls as $X$ rises. The typical error factor is $10^{\rm rms}$ of $\log_{10}(\text{model}/\text{CT})$.}
\label{tab:fits}
\centering
\small
\begin{tabular}{lrc}
\toprule
Indicator $X$ & $m$ & Typical error factor \\
\midrule
$\Tmax$, 99th percentile & $-14.9$ & 3.0 \\
$\Tmax$, median & 12.4 & 3.0 \\
Fraction of cells with $\Tmax>T_b$ & 12.8 & 2.5 \\
Superheat-based criterion, best $(T^\ast,n)$ & 1 & 3.3 \\
Steady pool depth $D$ & 4.4 & 1.6 \\
Steady pool $D/W$ & 10.3 & 1.3 \\
Per-cell $D_{\rm pass}/W_{\rm pass}$ (Eq.~\ref{eq:kh}) & 8 & 1.6 \\
\bottomrule
\end{tabular}
\end{table}

\paragraph{Powder absorptivity / aspect ratio model} Table~\ref{tab:pv} and Fig.~\ref{fig:pv} (blue) give the results of the powder absorptivity / aspect ratio model on the $P$--$v$ map. It differs from the bare-plate absorptivity / superheat model in three respects at once: the absorptivity, the keyhole criterion and the detection limit. Their effects can still be told apart, because the LOF and keyhole parts of the porosity respond to different changes. The LOF part does not depend on the keyhole criterion, so its improvement comes from the absorptivity and the detection limit. The keyhole part is compared in Table~\ref{tab:fits} for every indicator on the same simulations, with the powder absorptivity applied, so the differences there come from the criterion alone. Twelve of the 17 points are within a factor of 2 of CT over a porosity range of 0.007--18\%, and the ratio of model to CT is 0.44--5.5, compared with 0.19--400 for the bare-plate absorptivity / superheat model. Because the two inferred quantities were fitted to the whole map and not case by case, the agreement in porosity trends across both regimes suggests that the model captures the underlying physics and has some predictive ability for other conditions, which the hatch-spacing and contour-offset series test in Section~\ref{sec:heldout}.

\begin{figure}[t]
\centering
\includegraphics[width=0.79\textwidth]{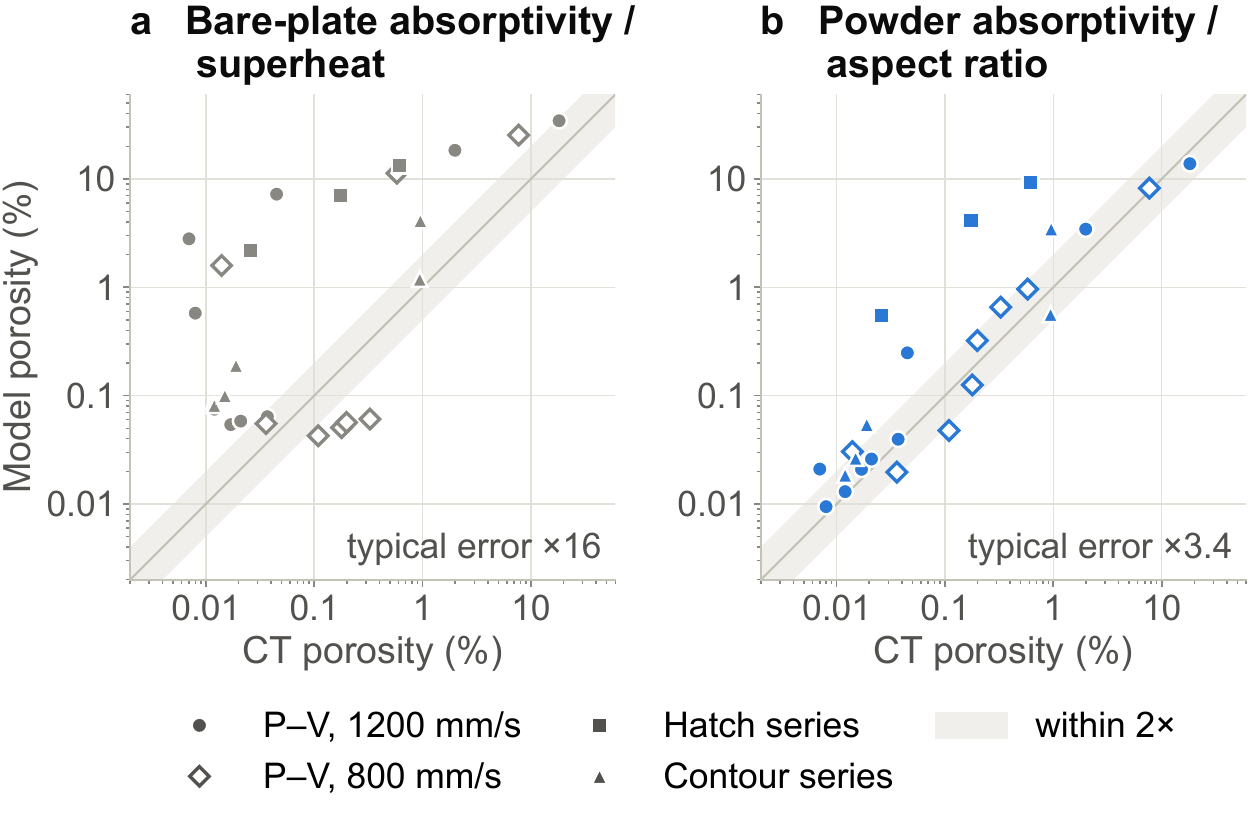}
\caption{Model versus CT porosity at all 25 conditions: (a) bare-plate absorptivity / superheat, (b) powder absorptivity / aspect ratio. Each panel gives the typical error factor.}
\label{fig:parity}
\end{figure}

The largest deviations, at \SI{197}{W} and \SI{224}{W} (\SI{1200}{mm/s}; factors of 5.5 and 3.0), lie in the transition from LOF to dense material, where the predicted pores (24--\SI{28}{\micro m}) are close to the CT detection limit. These two points are very sensitive to the readout. With a limit of \SI{30}{\micro m} instead of \SI{20}{\micro m}, the ratios become 0.31 and 0.96, whereas applying the CT rule (every pore of at least 8 voxels) would raise them. Over all 25 conditions, 15 are within a factor of 2 and the typical error factor is 3.4 (Fig.~\ref{fig:parity}); most of the remaining error comes from the hatch series.

\begin{table}[t]
\caption{Power--velocity map: CT porosity~\cite{duPlessis2019} and model predictions (buried layer~1, outer \SI{30}{\micro m} of the scan area excluded). Bare-plate absorptivity / superheat: minimum bare-plate absorptivity with the superheat-based criterion, all unfused cells counted. Powder absorptivity / aspect ratio: minimum powder absorptivity with the aspect-ratio-based criterion, pores $\geq\SI{20}{\micro m}$. ``Ratio'' is model/CT. $D_{\rm pass}/W_{\rm pass}$: median over the columns of the pass aspect ratio of Eq.~\eqref{eq:kh}, which differs from the steady pool $\DW$ of Fig.~\ref{fig:kh}b.}
\label{tab:pv}
\centering
\footnotesize\setlength{\tabcolsep}{4pt}
\begin{tabular}{rrrrrrrrr}
\toprule
& & & \multicolumn{2}{c}{\shortstack{Bare-plate absorptivity /\\ superheat}} & \multicolumn{3}{c}{\shortstack{Powder absorptivity /\\ aspect ratio}} & \\
\cmidrule(lr){4-5}\cmidrule(lr){6-8}
$v$ (mm/s) & $P$ (W) & CT (\%) & total (\%) & ratio & LOF (\%) & KH (\%) & ratio & $D_{\rm pass}/W_{\rm pass}$ \\
\midrule
1200 & 100 & 18.2 & 34.4 & 1.9 & 13.80 & 0.0001 & 0.76 & 0.35 \\
1200 & 150 & 1.99 & 18.4 & 9.2 & 3.44 & 0.0011 & 1.73 & 0.47 \\
1200 & 197 & 0.045 & 7.22 & 161 & 0.243 & 0.0050 & 5.51 & 0.57 \\
1200 & 224 & 0.007 & 2.80 & 400 & 0.014 & 0.0067 & 3.00 & 0.55 \\
1200 & 252 & 0.008 & 0.577 & 72 & 0.0013 & 0.0082 & 1.18 & 0.56 \\
1200 & 280 & 0.012 & 0.0749 & 6.2 & 0 & 0.0130 & 1.08 & 0.58 \\
1200 & 308 & 0.017 & 0.0540 & 3.2 & 0 & 0.0209 & 1.23 & 0.61 \\
1200 & 336 & 0.021 & 0.0582 & 2.8 & 0 & 0.0260 & 1.24 & 0.62 \\
1200 & 364 & 0.037 & 0.0639 & 1.7 & 0 & 0.0396 & 1.07 & 0.65 \\
800 & 90 & 7.70 & 25.3 & 3.3 & 8.21 & 0.0006 & 1.07 & 0.43 \\
800 & 120 & 0.580 & 11.3 & 19 & 0.957 & 0.0033 & 1.66 & 0.53 \\
800 & 160 & 0.014 & 1.59 & 113 & 0.020 & 0.0104 & 2.17 & 0.59 \\
800 & 200 & 0.036 & 0.0552 & 1.5 & 0 & 0.0197 & 0.55 & 0.62 \\
800 & 240 & 0.109 & 0.0426 & 0.39 & 0 & 0.0477 & 0.44 & 0.68 \\
800 & 280 & 0.179 & 0.0506 & 0.28 & 0 & 0.1254 & 0.70 & 0.74 \\
800 & 320 & 0.199 & 0.0566 & 0.28 & 0 & 0.3221 & 1.62 & 0.80 \\
800 & 360 & 0.327 & 0.0608 & 0.19 & 0 & 0.6551 & 2.00 & 0.86 \\
\bottomrule
\end{tabular}
\end{table}

\subsection{Predictions for the hatch-spacing and contour-offset series}
\label{sec:heldout}
\begin{figure}[t]
\centering
\includegraphics[width=\textwidth]{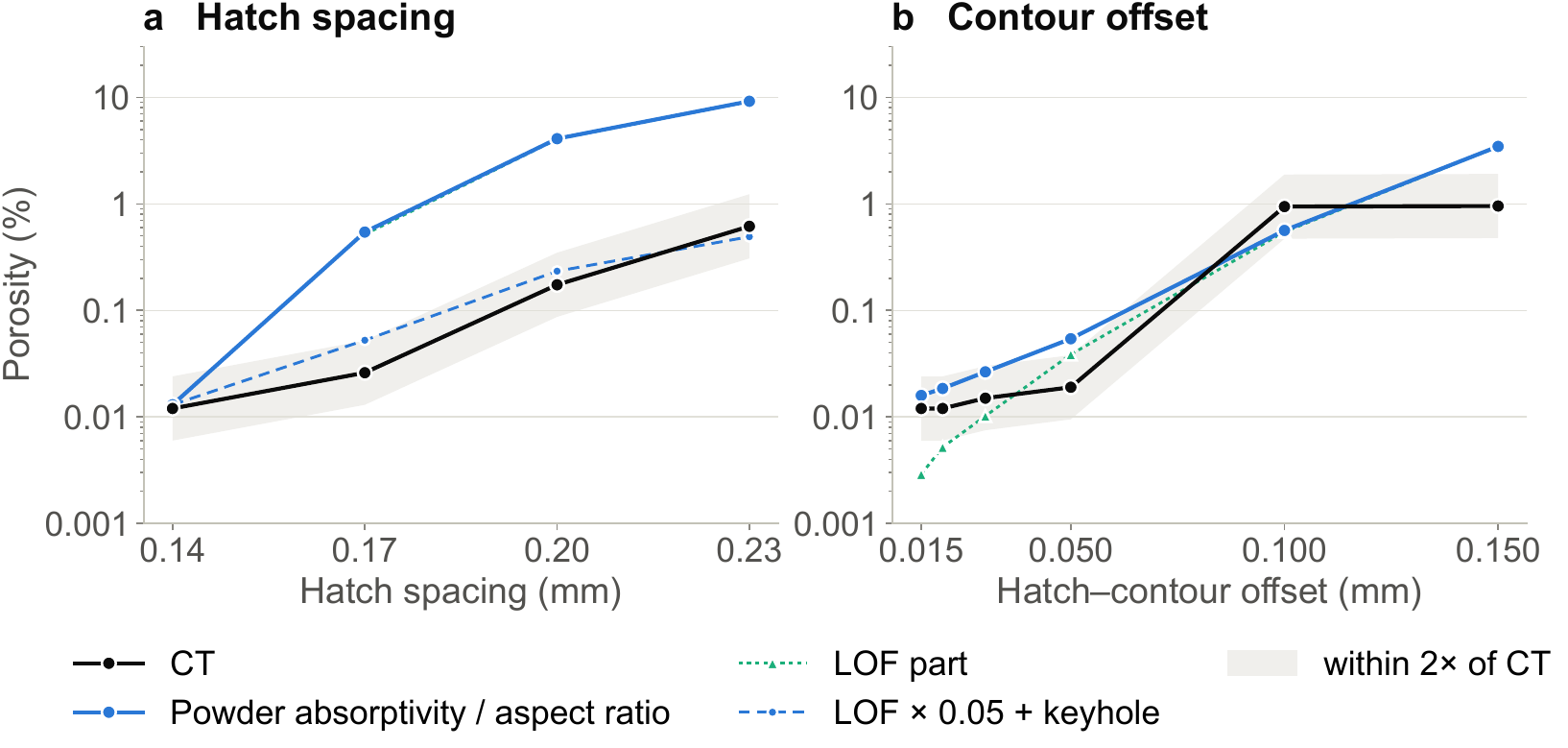}
\caption{Held-out series at \SI{280}{W} and \SI{1200}{mm/s}: (a) hatch spacing, (b) contour offset. CT~\cite{duPlessis2019} and the powder absorptivity / aspect ratio model, LOF plus keyhole part. Dashed in (a): LOF part multiplied by 0.05, the fraction of the unfused volume that CT would see as pore. Contour-series values are rescaled to the \SI{5}{mm} cube by perimeter/area.}
\label{fig:series}
\end{figure}

\begin{figure}[t]
\centering
\includegraphics[width=\textwidth]{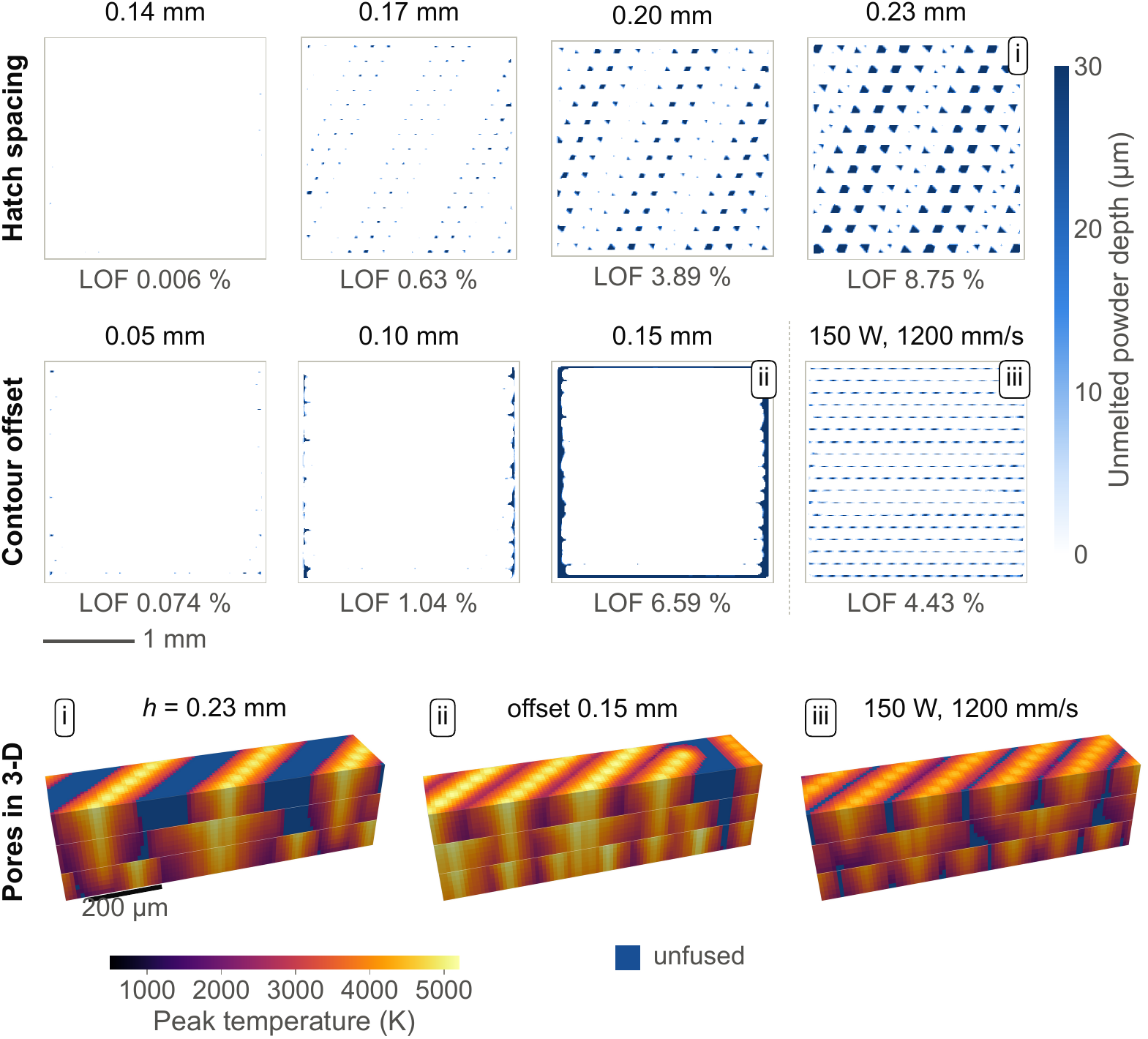}
\caption{Lack of fusion in buried layer~1 with the powder absorptivity. Top and middle rows: unmelted powder depth per $(x,y)$ column of the \SI{10}{\micro m} defect mesh (\SI{30}{\micro m}: whole layer unfused) and the unfused volume fraction of the layer. Top: hatch spacing (0.14~mm is the nominal process); pores form where the valleys between tracks of successive rotated layers cross. Middle: contour offset, with a band at the hatch--contour gap; the panel set apart at the right is the \SI{150}{W}, \SI{1200}{mm/s} point of the $P$--$v$ map, with channels between the tracks. Bottom: 0.2 by \SI{0.9}{mm} blocks of the three cases tagged i--iii in the rows above, through the three layers, cut across the layer-1 tracks as in Fig.~\ref{fig:model}; thickness exaggerated threefold.}
\label{fig:maps}
\end{figure}

Without further adjustment, the powder absorptivity / aspect ratio model reproduces the contour-offset series with model-to-CT ratios of 0.60--3.6, four of the six offsets within a factor of 2 (Fig.~\ref{fig:series}b). It captures the rise from a near-dense plateau at offsets up to \SI{0.05}{mm} to about 1\% porosity at \SI{0.10}{mm}, and it places the porosity in a band at the hatch--contour gap, just below the surface, where the CT images of these cubes show it (Figs.~7 and 8 of Ref.~\cite{duPlessis2019}). The published data give no pore positions, so this comparison is qualitative. In the model the band is densest where hatch tracks start and stop (Fig.~\ref{fig:maps}, middle row). At offsets up to \SI{0.03}{mm} most of the predicted porosity is the keyhole part (0.013--0.016\%); the LOF part alone gives only 0.24--0.68 of the CT value, so the agreement there rests on the keyhole criterion. At \SI{0.15}{mm} the model over-predicts 3.6-fold, because the unmelted strip keeps widening with the gap while the measured porosity levels off.

The model also follows the trend of the hatch series: between $h=0.17$ and \SI{0.23}{mm} its porosity rises 7.5-fold and then 2.2-fold per step, compared with 6.7-fold and 3.5-fold in CT (Fig.~\ref{fig:series}a). It over-predicts, however, by a roughly constant factor of 15--24 for $h\geq\SI{0.17}{mm}$, where the keyhole part is at most 5\% of the total. Beyond $h=\SI{0.14}{mm}$ the neighboring track no longer preheats the pool, and the layer-1 pool width drops from 177 to 142--\SI{153}{\micro m}. Each layer then leaves unmelted valleys 20--\SI{80}{\micro m} wide, and where the valleys of successive rotated layers cross, a regular array of pores 23--\SI{59}{\micro m} in size forms (Fig.~\ref{fig:maps}, top and bottom rows). Pores of this size would be visible to CT, yet the measured porosity is only about 5\% of their volume.

The likely reason is that the LOF criterion counts the whole unfused volume between tracks as pore. In the cube, an unmelted gap still holds powder particles, which fill about half of it and which CT counts as solid, and in gaps of 20--\SI{80}{\micro m}, one or two particles wide, most of the remaining space is smaller than the \SI{20}{\micro m} detection limit. Partial sintering next to the hot tracks would reduce this space further. Unmelted particles inside lack-of-fusion pores are visible in the CT images of Ref.~\cite{duPlessis2019}, and whether CT counts such trapped powder as solid or void depends on the CT voxel size~\cite{Promoppatum2022}. The wide LOF channels on the $P$--$v$ map (the \SI{150}{W}, \SI{1200}{mm/s} panel of Fig.~\ref{fig:maps}), which the model reproduces with model-to-CT ratios of 0.76--1.7, do not show this excess, so the effect is specific to narrow gaps. If the unfused volume of the hatch series is multiplied by 0.05, the model matches the CT values (Fig.~\ref{fig:series}a, dashed). The same effect would explain the over-prediction at 197--\SI{224}{W}, where the predicted pores are 24--\SI{28}{\micro m}. A correction for small LOF pores ($\lesssim\SI{60}{\micro m}$) would account for both, but it would have to be fitted to the same data, so we did not adopt one. Testing the explanation requires CT at a finer voxel size or sections of the hatch-series cubes.

\subsection{Effect of the readout}
\label{sec:readout}
Two parts of the readout change the predicted porosity by more than a factor of 2. The first is remelting: most of the powder left unfused in one layer is melted when the next layer is scanned, and in the hatch series the top layer, which is not remelted, contains 4--24 times more LOF than buried layer~1. Recording only the current layer over-predicts the porosity at the nominal process about 50-fold.

\begin{figure}[t]
\centering
\includegraphics[width=0.66\textwidth]{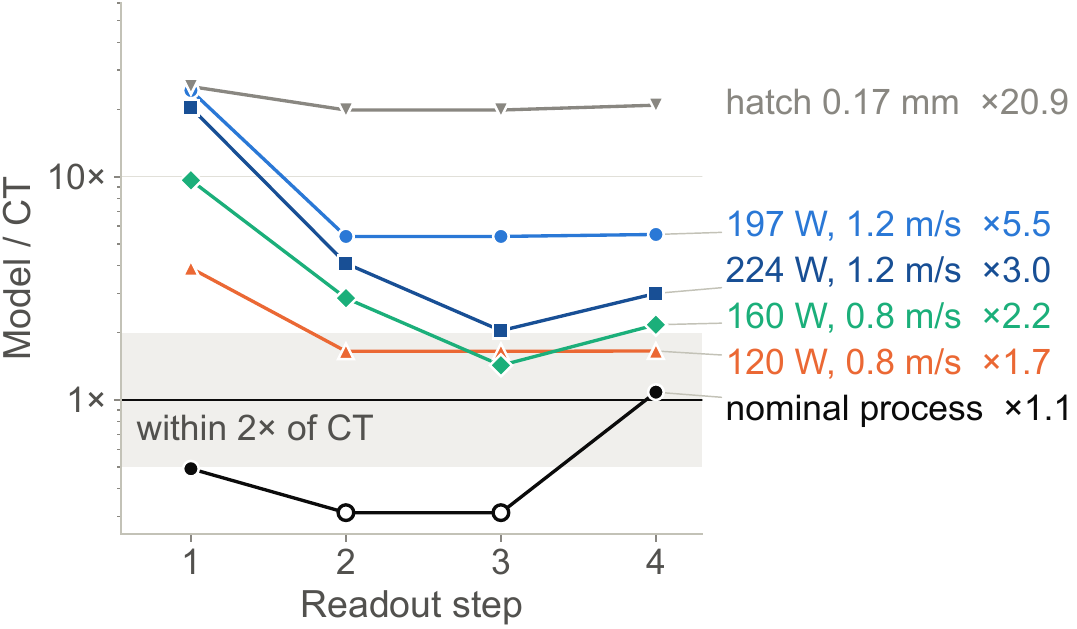}
\caption{Ratio of model to CT porosity~\cite{duPlessis2019} after each readout step at six conditions (powder absorptivity / aspect ratio). Step 1: all LOF cells of buried layer~1; step 2: pores at least \SI{20}{\micro m} across, the CT detection limit; step 3: edge band rescaled to the \SI{5}{mm} cube; step 4: keyhole part added. Labels: final ratio; open symbols: no LOF left.}
\label{fig:readout}
\end{figure}

The second is the detection limit: near the porosity minimum, most of the predicted LOF volume is in pores smaller than \SI{20}{\micro m}, and removing these pores lowers the LOF value 2- to 10-fold at 120 and \SI{160}{W} (\SI{800}{mm/s}) and at 197 and \SI{224}{W} (\SI{1200}{mm/s}), but only 1.3-fold for the hatch series, where the pores are larger (Fig.~\ref{fig:readout}).

\subsection{Reduced domain: accuracy and cost}
\label{sec:cost}
\begin{figure}[t]
\centering
\includegraphics[width=\textwidth]{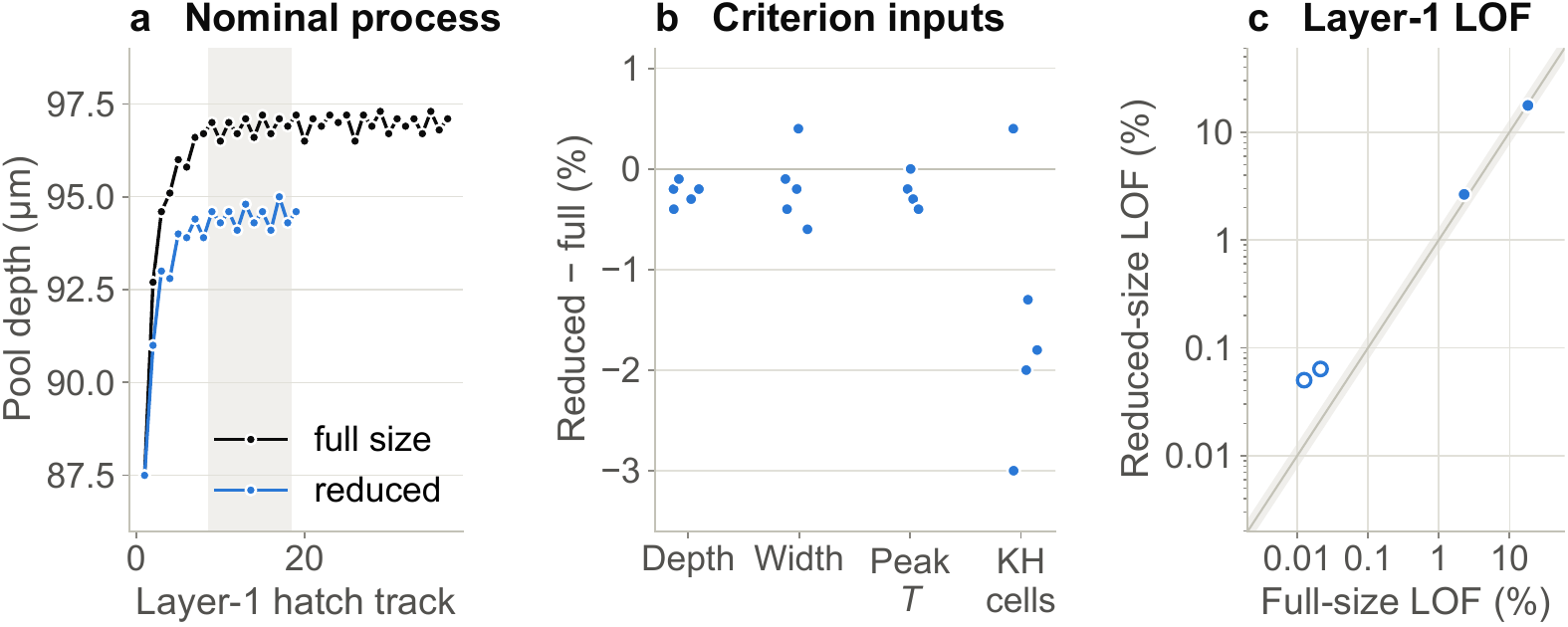}
\caption{Reduced (\SI{2.5}{mm}) versus full-size (\SI{5}{mm}) domain. (a) Maximum pool depth per layer-1 track at the nominal process; shaded: tracks 9--18, used for the steady values. (b) Relative deviation of the criterion inputs at the five conditions: pool depth, width, peak temperature and fraction of keyhole (KH) cells above boiling. (c) Layer-1 LOF, bulk (filled) and edge band at the hatch--contour gap (open); shaded: within a factor of 1.3.}
\label{fig:verif}
\end{figure}

We compared the two domains at the five conditions listed in Section~\ref{sec:reducedmethod} (Fig.~\ref{fig:verif}). At the nominal process, the steady pool depth differs by $-0.19\%$ when positions are matched. Over the five conditions, pool depth agrees within 0.4\%, width within 0.6\%, peak temperature within 0.4\% and the fraction of cells above boiling within 3.0\%. The pool length agrees within 1.2\% at 150 and \SI{224}{W} and at \SI{800}{mm/s}. At 280 and \SI{364}{W} it is 4\% and 29\% shorter in the reduced domain, because the longest pools (up to \SI{2.2}{mm} in the full-size domain) do not reach their full length on the shorter tracks. Pool length does not enter either defect criterion, and the depth and width of these pools differ by less than 1\%.

Where the LOF exceeds 5\% (\SI{150}{W}), the two domains agree within 3\%. In the transition to dense material (\SI{224}{W}), the reduced domain gives 16\% more LOF, so near the porosity minimum the domain reduction adds an error of about a factor of 1.2. The LOF band at the hatch--contour gap is larger in the reduced domain, as expected from its larger perimeter/area. At the two conditions where this band is large enough to compare (the nominal process and \SI{200}{W} at \SI{800}{mm/s}, with 0.021\% and 0.013\% in the full-size domain), the ratio of reduced to full-size band is 3.0 and 4.0, so the halved value used in the readout overstates the full-size band by a factor of 1.5 to 2. The contour series, in which this band carries most of the LOF, was simulated on the reduced domain only.

At the nominal process, a reduced-domain case took \SI{0.87}{h} on one GPU, compared with \SI{7.2}{h} for the full-size domain; across the campaign, reduced-domain cases took 0.6--\SI{2.0}{h}, so the 25 conditions require one to three GPU-days, which is short enough to screen a process window with a thermal--fluid model. The domain reduction requires that the beam-return time is preserved (Eq.~\eqref{eq:gap}) and that the edge band is rescaled to the size of the part, and it holds only for tracks that are long compared with the melt pool; none of these steps is specific to PHOENIX.

\section{Discussion}
\label{sec:discussion}

On the LOF side, the position of the LOF boundary was set by the absorbed energy, whereas the amount of porosity inside the LOF region depends on how the unfused volume is counted (Section~\ref{sec:heldout}). We corrected the boundary through the absorbed energy, which is the least constrained input, but the minimum powder absorptivity may also compensate for other inputs, such as the powder conductivity, the beam size or the thickness of the powder layer, which in a real build exceeds the nominal \SI{30}{\micro m} once the layers below have consolidated. Absorptivity laws measured on bare plates underestimate the coupling into a powder bed~\cite{Trapp2017}, and the inversion of Section~\ref{sec:protocol} offers a simple way to check the coupling against CT porosity where such data exist. Here it gave 0.43--0.57, above the bare-plate value of 0.26, as expected for a powder layer. The inferred value rests on the assumption that CT sees the whole unfused volume in the wide low-power channels. If CT saw only half of it, the implied absorptivities at \SI{120}{W} (\SI{800}{mm/s}) and 150--\SI{197}{W} (\SI{1200}{mm/s}) would fall by at most 0.05, but those at the lowest power of each speed (\SI{100}{W} at \SI{1200}{mm/s} and \SI{90}{W} at \SI{800}{mm/s}) would fall by 0.10 at \SI{90}{W} and by more than 0.17 at \SI{100}{W}, because there the LOF fraction changes slowly with the absorbed energy.

On the keyhole side, $\Tmax$ is a poor indicator of keyhole porosity. In a model without evaporation it rises far above the boiling point and saturates under the beam, and even with an evaporation model it would change little with scan speed, whereas the measured porosity changes tenfold. Keyhole pores form when a deep vapor depression becomes unstable~\cite{Cunningham2019,Zhao2020}, and although a thermal--fluid model without a vapor depression cannot follow that instability, it still computes the depth-to-width ratio of the melt pool, which serves here as a proxy for the stability of the depression. This is consistent with CT process maps of Ti-6Al-4V in which keyhole porosity follows the melt-pool shape~\cite{Gordon2020}, with printability maps that use a depth-to-width threshold~\cite{Johnson2019} and with the scaling of keyhole depth and porosity by the keyhole number~\cite{Gan2021}. The aspect-ratio-based criterion is steep: a 10\% rise in the depth-to-width ratio raises the predicted keyhole porosity about twofold per cell ($m=8$) and threefold per case ($m=10.3$). It was fitted for one alloy, machine and beam size, so its coefficients will have to be refitted for other conditions. A dimensionless group of process and material parameters, such as the keyhole number, might carry over to other alloys and machines without refitting; we have not yet tested this against the present data.

The comparison with CT also depends on the readout. Remelting and the detection limit each changed the predicted porosity by more than a factor of 2 (Section~\ref{sec:readout}), the perimeter scaling halved the LOF wherever the band at the hatch--contour gap dominates, and near the porosity minimum the result depends on the assumed detection limit. Studies that compare simulated with CT-measured porosity should therefore state how these effects are treated. Other simplifications of the present model are the missing evaporation, which overestimates the peak temperatures, a single contour pass instead of two, and a fixed preheat of \SI{500}{K} for every layer.

At about one GPU-hour per condition, the model can screen a process window in a few GPU-days, which makes it practical for qualification, toolpath design and porosity control. In qualification, the porosity map of a new alloy, a different machine or a new batch of powder can be predicted before the build and the CT effort concentrated on the conditions near the LOF and keyhole boundaries, where the model is least certain. In toolpath design, the criteria act on the recorded pass geometry and peak temperature at every point of the part, so hatch spacing, contour offset, stripe layout and the scan order of thin walls and overhangs can be screened for the pore bands and pore arrays seen in the hatch and contour series, which a process map alone does not reveal. The aspect-ratio-based criterion also gives porosity control a target quantity, the melt-pool depth-to-width ratio, that in-situ sensing of the pool can monitor and that power or speed can regulate. Each use requires the coupling and the keyhole coefficients to be established for the material in question, for which the inversion and the fit used here need CT data at about a dozen conditions.

\section{Conclusions}
\label{sec:concl}
Defect criteria based on thermal descriptors from a multi-track, multi-layer thermal--fluid model were developed to predict lack-of-fusion and keyhole porosity in laser powder bed fusion, and were compared with X-ray CT porosity of Ti-6Al-4V at 25 process conditions spanning laser power, scan speed, hatch spacing and contour offset. The main conclusions are as follows.
\begin{itemize}
\item The melt-pool aspect ratio is a better descriptor of keyhole porosity than the peak temperature or the superheat. At similar peak temperatures, the measured porosity was about ten times higher at \SI{800}{mm/s} than at \SI{1200}{mm/s}. Slower scans produced deeper, narrower pools, and porosity at both speeds followed a single power law of the depth-to-width ratio, with a typical error factor of 1.3, compared with 2.5 to 3.3 for the peak-temperature-based descriptors.
\item On the lack-of-fusion side, the CT data imply a minimum powder absorptivity of about 0.5 (0.43 to 0.57), well above the minimum bare-plate value of 0.26. With this value, the predicted lack-of-fusion boundary agrees with the measured one at both scan speeds.
\item With the minimum powder absorptivity and the aspect-ratio-based keyhole criterion, 12 of the 17 power--velocity conditions fall within a factor of 2 of the CT porosity over a range of 0.007 to 18\%. With the minimum bare-plate absorptivity and the superheat-based criterion, only 3 of the 17 are within a factor of 2, and the deviation reaches a factor of 400.
\item Because no parameter was adjusted for individual cases, the agreement in both regimes indicates that the model captures the underlying physics. This is supported by the contour-offset series, which was not used for calibration: the model predicts the rise in porosity with offset, with model-to-CT ratios of 0.60 to 3.6, and places the pores in a band just below the surface, as in the published CT images.
\item The model follows the trend of the hatch-spacing series but over-predicts its porosity by a factor of 15 to 24 for hatch spacings of \SI{0.17}{mm} and above. The lack-of-fusion criterion counts the entire unfused volume between tracks as pore, whereas this volume is largely filled with unmelted powder; the measured porosity corresponds to about 5\% of the predicted unfused volume.
\item To be compared with CT, the simulated porosity has to be taken only from layers already remelted by later ones and only from pores large enough for CT to detect. Each of these two steps changes the predicted porosity by more than a factor of 2.
\item A reduced simulation domain with matched beam-return times keeps the melt-pool depth, width and peak temperature within 0.6\% of the full-size values and reduces the computing time per condition about eightfold, to about one GPU-hour. At this cost, a full process window can be screened in one to three GPU-days, which makes the approach practical for process qualification, toolpath design and porosity control.
\end{itemize}

\backmatter

\bmhead{Acknowledgements}
This work was supported by the National Science Foundation under CAREER Award No.\ CMMI-2541585.

\bmhead{Data availability}
The PHOENIX source code is licensed under the GNU General Public License v3.0 and is cited as release PHOENIX-1.0 of its GitHub repository~\cite{PHOENIX}. The simulations were run with an earlier development version (its mushy-zone exponent is noted in Section~\ref{sec:model}). The models added since are switched off by default, and PHOENIX-1.0 reproduces the results at the nominal process and at \SI{150}{W} and \SI{1200}{mm/s}: pool depth, width and peak temperature within \SI{0.5}{\percent}, lack-of-fusion porosity within \SI{0.3}{\percent} and keyhole part within \SI{3}{\percent}. Until the repository is made public, the code is available from the corresponding author on request, as are the simulation inputs, result tables and figure scripts.

\bmhead{Conflict of interest}
The authors declare that they have no conflicts of interest.

\bibliography{refs}

\end{document}